\documentclass[aps,prl,twocolumn,footinbib,bibnotes,preprintnumbers]{revtex4-1}

\usepackage[utf8]{inputenc}
\usepackage{amsmath,amsfonts,amssymb}
\usepackage[english]{babel}
\usepackage{hyperref}
\usepackage{tikz}
\usepackage{physics}
\usepackage[pass]{geometry}

\makeatletter
\def\section{\@startsection{section}{1}{\z@}{0.45cm \@plus.5ex \@minus .2ex}{0.25cm}{\normalfont\small\bfseries\centering}}
\makeatother

\newcommand{\ve}{\varepsilon}
\newcommand\diff{\mathrm{d}}
\newcommand{\largeD}{large-\hspace{-0.1em}$D$ }

\hypersetup{
  pdftitle={Gravitational Collapse, Criticality and Universality In Infinite Dimensions},
  pdfauthor={Craig R. Clark and Guilherme L. Pimentel}
}

\begin{document}
\raggedbottom

\pagenumbering{roman}
\newgeometry{top=2cm,bottom=2cm,left=2cm,right=2cm}
\onecolumngrid
\pagestyle{empty}
\thispagestyle{empty}

\begingroup
\fontsize{11}{15.5}\selectfont
\setlength{\parindent}{0pt}

\begin{center}
  {\fontsize{16}{18}\selectfont\bfseries
  Gravitational Collapse, Criticality and Universality In Infinite Dimensions\par}
\end{center}

\vspace{30pt}
\begin{center}
  {\fontsize{12}{18}\selectfont
  Craig R. Clark\hypertarget{front-author-clark}{\hyperlink{front-email-clark}{\textsuperscript{*}}}
  and
  Guilherme L. Pimentel\hypertarget{front-author-pimentel}{\hyperlink{front-email-pimentel}{\textsuperscript{\ensuremath{\dagger}}}}\par}
\end{center}

\begin{center}
  \vspace{8pt}
  \textit{Scuola Normale Superiore and INFN, Piazza dei Cavalieri 7, 56126, Pisa, Italy}
\end{center}

\vspace{0.4cm}
\begin{center}\textbf{Abstract}\end{center}

We derive the universal critical exponent of spherically symmetric perfect-fluid collapse in infinite spacetime dimensions, addressing a longstanding challenge in gravitational critical phenomena. To establish this, we analyse the spectrum of perturbations that break the self-similarity of the critical spacetime. Sonic analyticity selects the allowed Lyapunov exponents of the perturbations through a sequence of polynomial equations derived from large-order perturbative coefficients. The resolved spectrum contains a structured tower of decaying modes and one physical growing mode. We obtain a ``mean-field-like'' length-scaling exponent $\gamma=1/2$, independent of the fluid equation of state.

\par
\endgroup

\vfill
\noindent\rule{0.3\textwidth}{0.4pt}\par
\begingroup
\footnotesize
\setlength{\parindent}{0pt}
\hypertarget{front-email-clark}{\hyperlink{front-author-clark}{\textsuperscript{*}}}\,
\href{mailto:craig.clark@sns.it}{craig.clark@sns.it}\par
\hypertarget{front-email-pimentel}{\hyperlink{front-author-pimentel}{\textsuperscript{\ensuremath{\dagger}}}}\,
\href{mailto:guilherme.leitepimentel@sns.it}{guilherme.leitepimentel@sns.it}\par
\endgroup

\clearpage

\thispagestyle{empty}
\begingroup
\fontsize{11}{15.5}\selectfont
\setlength{\parindent}{0.2in}

This is the third in a series of papers on the critical gravitational collapse of a perfect fluid. The main goal of these papers is to establish techniques that allow us to construct the critical spacetime and analytically compute the scaling exponents associated with critical collapse, thereby giving insight into the origin of universality. In order to give an overview of the results, we briefly summarise the contents of each paper:

\par\vspace{15pt}

In the first paper, ``A Guide to the Critical Collapse of a Perfect Fluid'', we review the previous literature connecting astrophysical studies of collapse with the modern picture of critical black hole formation, and set up the Einstein--Euler equations in an arbitrary number of spacetime dimensions. An important role is played by the spacetime that separates dispersion from black hole formation, which contains a naked singularity. This spacetime displays continuous self-similarity, which considerably simplifies and constrains the possible solutions of the equations of motion. We then analyse the conditions for analytic passage through a sonic point. By building numerical solutions in various dimensions, we suggest scalings of the physical quantities of interest with the number of spacetime dimensions $D$, serving as a starting point for the next papers.

\par\vspace{15pt}

In the second paper, ``To Infinity and Beyond: The Perfect Fluid Critical Spacetime'', we analytically construct the critical self-similar spacetime from the Einstein--Euler equations in an expansion in $1/D$. An essential part of the construction is to detect, and ultimately forbid, the presence of a Stokes jump that signals an exponentially small nonanalytic contribution at the sonic point. Requiring this jump to vanish selects the central density and restricts the possible spacetimes to be in a discrete family, one of which is the naked singularity that controls critical collapse. This selection condition is extracted from large-order perturbative coefficients, and so we review the necessary asymptotic and resurgence techniques as needed. Interestingly, the collapsing core is well approximated at leading order by a piece of a crunching FLRW cosmology, relating the local geometry near the naked singularity to that of a big crunch.

\par\vspace{15pt}

In the third paper, ``Gravitational Collapse, Criticality and Universality In Infinite Dimensions'', we study small perturbations of the critical spacetime at leading order in $1/D$. The same sonic analyticity condition that selected the central density in the second paper now selects the allowed Lyapunov exponents. Within the smooth, spherically symmetric sector, we show that all but two perturbations are decaying, and hence irrelevant. One of the growing perturbations is a gauge mode and thus unphysical; the other growing perturbation is physical. This supports the codimension-one interpretation of the critical spacetime and provides a perturbative explanation of the universality in the critical collapse of a perfect fluid. Moreover, the physical growing mode gives a ``mean-field-like'' length-scaling exponent of $1/2$, independent of the equation of state of the fluid at leading order.

\par
\endgroup
\clearpage

\restoregeometry
\twocolumngrid
\pagenumbering{arabic}
\pagestyle{article}

\title{Gravitational Collapse, Criticality and Universality In Infinite Dimensions}

\author{Craig R. Clark}
\email{craig.clark@sns.it}
\affiliation{Scuola Normale Superiore and INFN,
Piazza dei Cavalieri 7, Pisa, 56126, Italy}

\author{Guilherme L. Pimentel}
\email{guilherme.leitepimentel@sns.it}
\affiliation{Scuola Normale Superiore and INFN,
Piazza dei Cavalieri 7, Pisa, 56126, Italy}

\begin{abstract}

We derive the universal critical exponent of spherically symmetric perfect-fluid collapse in infinite spacetime dimensions, addressing a longstanding challenge in gravitational critical phenomena. To establish this, we analyse the spectrum of perturbations that break the self-similarity of the critical spacetime. Sonic analyticity selects the allowed Lyapunov exponents of the perturbations through a sequence of polynomial equations derived from large-order perturbative coefficients. The resolved spectrum contains a structured tower of decaying modes and one physical growing mode. We obtain a ``mean-field-like'' length-scaling exponent $\gamma=1/2$, independent of the fluid equation of state. 

\end{abstract}

\maketitle

\section{Introduction}

At the boundary between dispersion and black hole formation, gravitational collapse showcases remarkable universality, a phenomenon now observed in a myriad of numerical simulations since the 1990s \cite{Gundlach:2025yje,Choptuik:1992jv,Evans:1994pj,Choptuik:1996yg,Hod:1996ar,Husa:2000kr,Ventrella:2003fu}. In Type II collapse, this universality comes in two guises: different families of initial data near threshold approach the same self-similar critical spacetime, while black holes formed just above threshold obey universal scaling laws,
\begin{equation*}
    L_{\text{BH}}\propto (p-p_{*})^{\gamma}\,,\qquad M_{\text{BH}}\propto (p-p_{*})^{(D-3)\gamma}\,.
\end{equation*}
Here, $p$ labels a one-parameter family of initial data, such as the amplitude of the matter density, $p_{*}$ is its threshold value for black hole formation, and $D$ is the number of spacetime dimensions. The length critical exponent, $\gamma$, is independent of the choice of initial data family, depending only on the matter model and $D$ \cite{Maison:1995cc,Alvarez-Gaume:2008emf}. The critical spacetime contains a ``zero mass'' naked singularity, and therefore provides a setting in which to study singularity formation and possible quantum modifications \cite{Strominger:1993tt,Peleg:1996ce,Ayal:1997ab,Brady:1998fh,Kreienbuehl:2011rv,Benitez:2020szx,Benitez:2021zjs,Berczi:2021hdh,Zahn:2025tnh,Tomasevic:2025clf,Tomasevic:2025kqy,Wu:2026twk}.  At present, the critical spacetime and its critical exponent are determined primarily numerically, but their universality cries out for an analytic treatment.

Critical collapse was first observed for a massless scalar field, whose critical solution exhibits discrete self-similarity (DSS) \cite{Choptuik:1992jv}. Shortly after, perfect fluids with equation of state $p=w\rho$ were observed to show critical behaviour, with continuously self-similar (CSS) critical solutions instead \cite{Evans:1994pj,Maison:1995cc,Neilsen:1998qc}. This stronger symmetry reduces the background field equations from partial to ordinary differential equations, offering greater analytic control than in the DSS case. The freedom to vary $w$ also allows us to investigate the dependence of criticality on the matter. Together, these features make the perfect fluid a natural starting point for our analytic construction. 

The mechanism behind this universality can be understood in analogy with critical phenomena in statistical mechanics \cite{Koike:1995jm,Hara:1996mc}. A CSS solution is a ``fixed point'' of the rescaled evolution in phase space, and its linear perturbation spectrum determines its stability. Decaying (irrelevant) perturbations draw nearby trajectories towards it, erasing the details of the initial data, while a single physical growing (relevant) mode drives their departure towards dispersion or black hole formation. Tuning initial data near threshold suppresses the growing mode, allowing its evolution to approach the fixed point for an increasingly long interval. The Lyapunov exponent $k$ of the growing mode determines the length scaling exponent as
\begin{equation}
    \gamma=\frac{1}{k}\,.
    \label{eqn:lyapunovcritexp}
\end{equation}
Although this provides a conceptual explanation of critical scaling, our analytic understanding of gravitational critical phenomena remains poorly developed. A tractable analytic example would provide a setting in which to develop general frameworks analogous to mean-field theory and the $\varepsilon$ expansion \cite{PhysRevLett.28.240}. One important obstruction has been the absence of an obvious small parameter with which to organise a controlled perturbative approximation.

In this letter we use the inverse number of spacetime dimensions, $1/D$, as such a parameter \cite{Emparan:2013moa,Rozali:2018yrv,Emparan:2020inr}. In two companion papers, we constructed the CSS fixed point in the \largeD expansion, extending the Evans--Coleman or General Relativistic Hunter (a) (GRHA) solution known numerically in four dimensions \cite{Ori:1989ps, Harada:2001nh}. In that construction, the ordinary $1/D$ expansion appeared to be automatically analytic through a sonic point for any value of the central density. This was because the nonanalyticity was carried by exponentially small terms that had to vanish to ensure sonic analyticity, thereby fixing the free parameter. The same mechanism also determines the spectrum of analytic, spherically symmetric perturbations that break CSS here, with the Lyapunov exponent replacing the central density as the eigenvalue. Using asymptotic techniques, we reduce both the background and perturbation eigenvalue problems to tracking the stabilising roots of polynomials derived from large-order perturbative coefficients. 

At leading order in $1/D$, with $k=k_{0}+\mathcal{O}(1/D)$, the resolved spectrum contains two positive real Lyapunov exponents and a tower of decaying modes. One relevant mode is pure gauge, while the physical growing mode has $k_{0}=2$. This gives a ``mean-field-like'' critical exponent that is independent of $w$ at leading order,
\begin{equation}
    \gamma=\frac{1}{2}+\mathcal{O}(1/D)\,.
\end{equation}
The resolved spectrum containing only one physical growing mode supports the codimension-one interpretation of the fixed point within this perturbation sector. The $1/D$ expansion also allows corrections to $\gamma$ and their dependence on $w$ to be computed systematically.

\section{Setup}

We set $8\pi G_{D}=c=1$, and use comoving coordinates, with metric
\begin{equation}
    \diff{s}^{2}=-\alpha(t,r)^{2}\diff{t}^{2}+a(t,r)^{2}\diff{r}^{2}+R(t,r)^{2}\diff{\Omega}_{D-2}^{2}\,,
\end{equation}
where $\alpha$ is the lapse, $a$ is the radial metric function, $R$ is the areal radius and $\diff{\Omega}_{D-2}^{2}$ is the metric on the unit $(D-2)$-sphere. The comoving perfect fluid is represented by the stress tensor and linear equation of state
\begin{equation}
    \begin{aligned}
        T_{\mu\nu}= &\left(\rho(t,r)+p(t,r)\right)u_{\mu} u_{\nu}+ p(t,r)g_{\mu\nu}\,,\\
        \qquad &p=w\rho\,,\qquad 0<w<1\,,
    \end{aligned}
\end{equation}
where $u^{\mu}=\alpha^{-1}\delta_{0}^{\mu}$ is the fluid velocity.

The coordinates adapted to the self-similar homothety are \cite{Cahill:1970ew}
\begin{equation}
     x \equiv \log\left(\frac{r}{-t}\right)\,,\qquad \tau\equiv -\log\left(\frac{-t}{t_{0}}\right)\,,
     \label{eqn:coordsdef}
\end{equation}
where $t<0$ and $t_{0}>0$ is an arbitrary reference scale. The coordinate $x$ is invariant under the homothety, while $\tau$ tracks the shrinking scale as $t\to0^{-}$. A CSS background can consequently be written in terms of dimensionless functions of $x$ alone
\begin{equation}
    \begin{gathered}
        \alpha=\alpha(x)\,,\quad a=a(x)\,,\quad R=rS(x)\,,\\
        m=r^{D-3}M(x)\,,\quad \rho=r^{-2}\eta(x)\,,
    \end{gathered}
\end{equation}
where $m$ is the Misner--Sharp mass \cite{Misner:1964}. The Einstein--Euler system therefore reduces to a set of ordinary differential equations for the CSS background solution.

To help organise the solutions, let us define
\begin{equation}
    \begin{gathered}
        \ve\equiv \frac{1}{D-2} \,,\qquad \nu\equiv\frac{1-w}{1+w}\,,\qquad
        \Gamma_{F}\equiv\frac{1-\nu \ve}{1+\ve}\,,
    \end{gathered}
\end{equation}
where we are interested in the limit $\ve\to0^{+}$ at fixed $w$, with $\ve\ll w$.

Integrating the fluid conservation equations and fixing the time and radial gauges gives
\begin{equation}
    \alpha=\left(\frac{\eta_{0}}{\eta}e^{2x}\right)^{\frac{1-\nu}{2}}\,,\quad a=\left(\frac{\eta_{0}}{\eta}\right)^{\frac{1+\nu}{2}}S^{-1/\ve}\,,
    \label{eqn:lapse}
\end{equation}
leaving only two degrees of freedom \cite{Ori:1989ps,Carr_2000}. Imposing regularity at the centre as $x\to-\infty$ fixes one of these, leaving only one free parameter, which we may express as the dimensionless central density
\begin{equation}
    \eta_{0}\equiv \lim_{x\to-\infty}e^{-2x}\eta(x)=t^{2}\rho(t,0)\,.
\end{equation}

This remaining freedom is restricted by requiring analytic passage through a sonic point, where the constant-$x$ surfaces travel at the speed of sound, $\sqrt{w}$, relative to the fluid. Understanding how this boundary condition fixes the central density in the \largeD expansion is the key to both the background construction and the perturbation analysis that follows.

\section{The Self-Similar Background}

The final background system may be expressed most transparently in terms of
\begin{equation}
    \begin{gathered}
        y(x) \equiv \frac{1-\ve}{\ve^{2}}\,
      \frac{M}{S^{\frac{1+\ve}{\ve}}\eta}\,,\quad
      V_{x}(x)^{2} \equiv\left(-\frac{a}{\alpha}e^{x}\right)^{2}\,,\\
      T(x) \equiv V_{x}^{2}\left(\frac{\eta\, e^{-2x}}{\eta_{0}}\right)^{\nu}\,.
    \end{gathered}
\end{equation}
The signed quantity $V_{x}=-\sqrt{V_{x}^{2}}$ is the velocity of the constant $x$ hypersurfaces relative to the fluid, while $y$ tracks the areal motion of the comoving shells. By differentiating the constraint equation, we can write the background system as three first-order autonomous differential equations that schematically take the form
\begin{equation}
    \ve \frac{\diff{y}}{\diff{x}}=\cdots+\frac{N(y,T,V_{x}^{2};w,\ve,\eta_{0})}{V_{x}^{2}-w}\,
\end{equation}
with analogous equations for $T$ and $V_{x}^{2}$.
The singular point at $V_{x}^{2}=w$ is precisely the sonic point. Requiring analyticity there selects a discrete set of values for $\eta_{0}$, which therefore plays the role of a nonlinear eigenvalue.

\paragraph{The large-$D$ result.} The $\ve$ multiplying the highest derivative terms makes the background system a singular perturbation problem. Its \largeD description therefore requires regions with different dominant balances of the Einstein--Euler system, whose solutions are matched in their common overlaps \cite{BenderOrszag:1999}.

The inner region contains the regular centre and sonic point, describing an FLRW-like collapsing core. In the connecting region, infalling fluid shells become outgoing. Its leading solution resums the dominant exponential diagonal of the inner expansion, inheriting its regular-centre and sonic analyticity conditions. Above the transition at $w\simeq0.1136$, an outer region describes the asymptotically Minkowski future \cite{Carr:2002me}. However, this outer region imposes no additional boundary condition, so the connecting region suffices to determine the leading background eigenvalue.

We define the connecting coordinate and central density expansion as
\begin{equation}
    u \equiv \ve e^{2\Gamma_{F}x}\,, \qquad \eta_{0}=\eta_{00}+\mathcal{O}(\ve)\,,
\end{equation}
and write the dependent variables at fixed $u$ as
\begin{equation}
    \begin{gathered}
        y(u) \sim 1+\ve(Y_{1}(u)-2)+\cdots\,,\\
        T(u) \sim \frac{u}{\ve}T_{0}(u)+\cdots\,,\quad V_{x}^{2}(u) \sim \frac{u}{\ve}V_{0}(u)+\cdots\,.
    \end{gathered}
\end{equation}
Matching to the regular-centre inner solution gives the boundary conditions $Y_{1}\to0$ and $T_{0},V_{0}\to1$ as $u\to0^{+}$.

\paragraph{Analyticity and large-order selection condition.} At finite $\ve$, the sonic point lies at $u_{\text{sp}}=\ve w+\mathcal{O}(\ve^{2})$ and approaches zero as $\ve\to0^{+}$. For generic $\eta_{00}$, the nonanalytic sonic sector is therefore encoded in the factorially growing coefficients of a formal small-$u$ series
\begin{equation}
    Y_{1}(u)\sim\sum_{n\geq1}a_{n}u^{n}\,,
    \label{eqn:Y1series}
\end{equation}
whose late coefficients behave as
\begin{equation}
    \begin{gathered}
        a_{n}\sim \mathcal{C}_{b}\frac{\Gamma(n-\kappa)}{\chi^{n-\kappa}}\left[1+\mathcal{O}(n^{-1})\right]\\
        \chi=\frac{w}{2}\,,\qquad \kappa=\frac{w[(1+w)^{2}\eta_{00}-2]-1-3w}{2(1+w)}\,.
    \end{gathered}
    \label{eqn:ancoeffs}
\end{equation} 
To interpret this, and expose the nonperturbative sector encoded in these coefficients, we divide out the factorial growth using the Borel transform $\widehat{Y}_{1}$ \cite{Dorigoni:2014hea,Dunne:2026Lectures}. Darboux analysis of the rescaled coefficients $a_{n}/\Gamma(n+1)$ reveals a Borel singularity at $\zeta=\chi$ with local exponent $\kappa$ and amplitude controlled by $\mathcal{C}_{b}$. The Laplace integrals along contours passing above and below the branch cut on the positive real axis give two distinct lateral Laplace sums, whose difference is the Stokes jump,
\begin{equation}
    \mathcal{L}^{+}\big[\widehat{Y}_{1}\big](u)-\mathcal{L}^{-}\big[\widehat{Y}_{1}\big](u)\sim 2\pi i \mathcal{C}_{b}e^{-\chi/u}u^{\kappa}\,.
\end{equation}
Matching these sums to the regular-centre trajectory on the subsonic side identifies them with its upper and lower analytic continuations around the sonic branch point in the $x$-plane. The sonic discontinuity is therefore proportional to the Stokes jump, and so analytic sonic crossing requires $\mathcal{C}_{b}=0$. Removing this factorial sector leaves the series in Eq. \eqref{eqn:Y1series} convergent.

The large-order amplitude is not known in closed form, but it may be estimated by
\begin{equation}
    \mathcal{C}_{b,n}\equiv \frac{\chi^{n-\kappa}}{\Gamma(n-\kappa)}a_{n}\,, \qquad \lim_{n\to\infty}\mathcal{C}_{b,n}=\mathcal{C}_{b}\,.
\end{equation}
For fixed $\eta_{00}$ and sufficiently large $n$, the factor multiplying $a_{n}$ is nonzero, so we may approximate $\mathcal{C}_{b}=0$ by solving $a_{n}=0$. Since $a_{n}$ is a polynomial of degree $n$ in $\eta_{00}$ with $w$-dependent coefficients, the allowed eigenvalues can be estimated by tracking its roots as $n$ increases, retaining only those that stabilise.

The smallest positive limiting root corresponds to the homogeneous FLRW solution, while the next selects the GRHA critical solution. We henceforth fix $\eta_{00}$ to this GRHA value.

We will now apply the same selection mechanism to the perturbations of this GRHA background, with the Lyapunov exponent replacing the central density as the eigenvalue.

\section{The Perturbations}

We linearly perturb the dimensionless fields, collectively denoted by $Z$, by breaking CSS according to
\begin{equation}
    Z(x,\tau) = Z_{b}(x)\left[1+\delta e^{k\tau}z_{p}(x)\right]+\mathcal{O}(\delta^{2})\,,
    \label{eqn:Perturbation}
\end{equation}
where $\delta$ is a small amplitude and subscripts $b,p$ denote background and perturbation functions respectively. With our definition of the coordinates, Eq. \eqref{eqn:coordsdef}, we can see that modes with $\operatorname{Re}(k)>0$ are relevant because they grow as the self-similar scale shrinks, while those with $\operatorname{Re}(k)<0$ instead decay and are hence irrelevant. The physical (non-gauge) growing modes drive departure from the critical solution and hence determine the codimension of its stable manifold.

Although the background was expressed in terms of $y,T$ and $V_{x}^{2}$, the perturbation equations are simpler in terms of $M,S$ and $y$. Linearising the Einstein--Euler equations about the background according to  Eq.~\eqref{eqn:Perturbation} gives two first-order linear differential equations for the perturbations $M_{p}$ and $S_{p}$, together with an algebraic constraint determining $y_{p}$. The two integration constants and $k$ give three free parameters, reduced to two after absorbing the overall amplitude into $\delta$. Regularity at the centre fixes one of these parameters, where the variables are normalised such that as $x\to-\infty$
\begin{equation}
    M_{p}\to 1\,,\qquad S_{p}\to-\frac{\ve}{w(1+\ve)}\,.
\end{equation}
Since the linearised equations are evaluated on the matched background, they inherit its sonic point. Analyticity there consequently supplies the second boundary condition once again, fixing the remaining parameter $k$.

With $k=k_{0}+\mathcal{O}(\ve)$, the perturbation equations also inherit the background coordinate scalings, allowing us to follow the same matched asymptotic construction here too. As in the background problem, the connecting region incorporates the regular-centre matching data and encodes the sonic nonanalyticity. This region therefore determines the leading eigenvalue condition on $k_{0}$. The leading scalings are
\begin{equation}
    \begin{aligned}
        M_{p}(u) &= M_{p,0}(u)+\mathcal{O}(\ve)\,,\\
        S_{p}(u) &= \ve S_{p,0}(u)+\mathcal{O}(\ve^{2})\,,\\
        y_{p}(u) &=\ve u y_{p,1}(u)+\mathcal{O}(\ve^{2})\,,
    \end{aligned}
\end{equation}
with $M_{p,0}(0)=1$ and $S_{p,0}(0)=-1/w$. Substituting them into the perturbation equations and expanding in $\ve$ at fixed $u$ gives the hierarchy of connecting equations. The leading constraint and evolution equations give
\begin{equation}
    S_{p,0}=-\frac{1}{w}M_{p,0}\,,\quad M_{p,0}'=-\frac{w}{2(1+w)}y_{p,1}\,,
\end{equation}
while a compatibility condition at the next order closes the leading system without requiring the subleading background functions. Eliminating $y_{p,1}$ gives a second-order linear differential equation for $M_{p,0}$, which we write using $\mathcal{D}=u\,\diff{}/\diff{u}$ as
\begin{equation}
     \begin{aligned}
     &0={}u(2\mathcal{D}+k_{0}+2-\nu)
           [V_{0}(2\mathcal D+k_{0})M_{p,0}]\\
     &-2w\mathcal{D}M_{p,0}-\left[(1-w^{2})\eta_{00}uT_{0}
           +\frac{2w^{2}}{1+w}Y_{1}\right]M_{p,0}\,.
     \end{aligned}
     \label{eqn:2ndorderpert}
\end{equation}

In analogy with the background computation, we look to capture this sonic nonanalyticity through the large-order behaviour of a formal series about the limiting location of the inherited sonic point, $u=0$,
\begin{equation}
    M_{p,0}(u)\sim\sum_{n\geq0}f_{n}u^{n}\,,\qquad f_{0}=1\,.
\end{equation}
The late coefficients again take the factorial form
\begin{equation}
    \begin{gathered}
        f_{n}\sim \mathcal{C}_{p}\frac{\Gamma(n-\beta)}{\chi^{n-\beta}}\\
        \chi=\frac{w}{2}\,,\qquad \beta=\kappa+1-k_{0}\,,
    \end{gathered}
    \label{eqn:fncoeffs}
\end{equation}
with the same singulant as the background. The same Borel--Laplace argument relates the Stokes jump of this factorial sector to the sonic discontinuity, and so analyticity requires $\mathcal{C}_{p}=0$. Since the recursion relations give $f_{n}$ as a polynomial of degree $2n$ in $k_{0}$, we again approximate the leading Lyapunov exponents by solving $f_{n}=0$, retaining only the roots that stabilise.

\section{The Leading-Order Spectrum}

\begin{figure}
    \centering
    \includegraphics[width=\columnwidth]{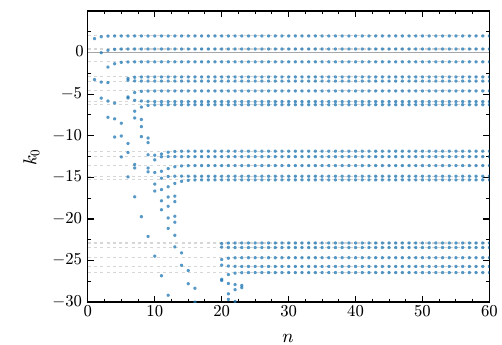}
    \caption{The real roots of $f_{n}=0$ up to $n=60$ at $w=0.4$. The limiting values of the roots that stabilise as $n$ increases approximate Lyapunov exponents satisfying the sonic analyticity condition.}
    \label{fig:RealRoots}
\end{figure}

We generated $f_{n}$ up to $n=100$ algebraically and tested its roots for values of $w$ throughout $0<w<1$. Figure \ref{fig:RealRoots} shows the convergence of the real roots of $f_{n}=0$ as the truncation order $n$ is increased up to $n=60$ at $w=0.4$. Increasing $n$ resolves progressively more irrelevant roots, but only two relevant roots ever stabilise. We find the same structure for all the values of $w$ tested.

\paragraph{The relevant physical mode.} The leading connecting problem admits the exact mode
\begin{equation}
    k_{0}=2\,,\quad M_{p,0}=\frac{Y_{1}}{a_{1}u}\,,\quad f_{n}=\frac{a_{n+1}}{a_{1}}\,,
\end{equation}
as may be verified by substitution into Eq.~\eqref{eqn:2ndorderpert}. The coefficient relation shows that the perturbation series inherits the geometric growth of the background series. The factorial sector is therefore absent, and the mode satisfies the leading sonic analyticity condition for every fixed $0<w<1$ when $\eta_{00}$ is tuned to any non-FLRW background eigenvalue.

\paragraph{The gauge mode.} The other positive Lyapunov exponent is generated by a residual time-reparametrisation. If we pull back under $t\mapsto g(t)$, the chosen lapse gauge in Eq.~\eqref{eqn:lapse} is preserved provided that
\begin{equation}
    g'(t)\left(\frac{t}{g(t)}\right)^{1-\nu}=1\,.
\end{equation}
Integrating and linearising this condition gives $\delta t/t\propto e^{\nu\tau}$. Since $x$ depends on $t$, this induces a shift $\delta x=-\delta t/t$ at fixed $r$, generating the exact Lyapunov exponent $k=k_{0}=\nu$. Its leading connecting profile is
\begin{equation}
    M_{p,0}=1-\frac{1}{2}Y_{1}\,.
\end{equation}
This pure gauge mode must be removed from the physical spectrum \cite{Alvarez-Gaume:2008emf}. 

\begin{figure}
    \centering
    \includegraphics[width=\columnwidth]{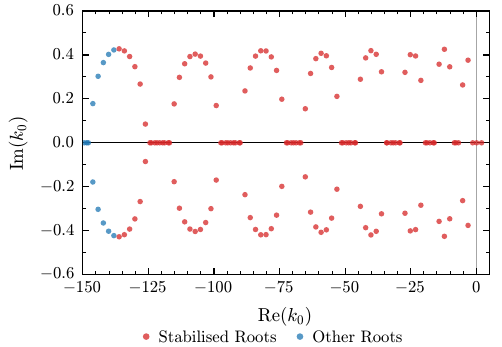}
    \caption{The complex roots of $f_{100}=0$ for $w=0.8$. Red points match the roots at $n=99$ within an absolute complex distance of $10^{-6}$ and are hence considered stabilised.}
    \label{fig:ComplexRoots}
\end{figure}

\paragraph{The irrelevant modes.} All remaining converged roots have $\operatorname{Re}(k_{0})<0$ and describe how near-critical evolutions relax towards the fixed point. Their eigenvalues depend on $w$, unlike the physical growing mode. Figure~\ref{fig:ComplexRoots} shows sequences of real roots that are interspersed with arcs of complex-conjugate pairs for $w=0.8$. The width and amplitude of these arcs change with $w$, and the arcs even disappear entirely from the resolved spectrum at sufficiently small $w$. This repeating pattern suggests an underlying analytic structure that may allow the more strongly damped part of the spectrum to be described systematically. 

\paragraph{Universality.} After removing the gauge mode, the converged spectrum therefore contains only one physical growing mode, $k_{0}=2$. This supports the codimension-one interpretation of the GRHA solution within the class of analytic, spherically symmetric perturbations studied here, providing a perturbative account of universality. A rigorous proof would require an exclusion argument for any new relevant modes appearing as $n$ is increased further. 

\section{Summary and Outlook}

We have studied the analytic, spherically symmetric perturbations of the GRHA critical spacetime in the \largeD limit. Sonic analyticity selected the allowed Lyapunov exponents by removing the nonanalytic sector encoded in the factorial growth of the leading connecting coefficients. At finite order, we approximated this condition by solving $f_{n}(w,k_{0})=0$ and retaining the roots that stabilised as $n$ increased.

Computing through $n=100$, we found a tower of irrelevant modes, one pure gauge mode and one physical growing mode with leading Lyapunov exponent $k_{0}=2$ throughout $0<w<1$. Using Eq.~\eqref{eqn:lyapunovcritexp}, this gives the ``mean-field-like'' length-scaling exponent
\begin{equation}
    \gamma\sim\frac{1}{2}+\gamma_{1}(w)\ve+\cdots\,,
\end{equation}
where the equation of state dependence enters at subleading orders \footnote{This dynamical length-scaling exponent should not be conflated with the square-root scaling observed for near-extremal black holes \cite{Murata:2013daa,Angelopoulos:2026bez}, which has a different origin and is not dependent on equation of state.}. This provides a controlled and systematically improvable analytic derivation of the leading critical exponent in gravitational collapse directly from the Einstein--Euler equations. The absence of additional physical growing modes in the computed spectrum also gives further evidence of the codimension-one interpretation of the GRHA solution within this perturbation sector. 

This has opened up several exciting directions for further investigation:
\begin{itemize}
    \item The recursion relations may provide a way to prove that no additional physical growing modes exist within this perturbation sector.
    \item Higher orders in $\ve$ are systematically computable and determine the dependence of $\gamma$ on $w$. They would also allow a systematic comparison with the numerical results at finite $D$ to be performed.
    \item The agreement with the conjectured \largeD value $\gamma=1/2$ for DSS massless scalar field collapse \cite{Emparan:2013xia} raises the question of whether a broader class of matter models shares this leading exponent. The methods presented here should be applicable to other CSS systems to test this \cite{Hamade:1995jx,Eardley:1995ns,Liebling:1996dx,Garfinkle:2000br,Lechner:2001ng,Alvarez-Gaume:2011pdm}. An extension to DSS may also be possible after accounting for the periodic dependence on $\tau$, with analyticity imposed at the past self-similar horizon rather than a sonic point \cite{Gundlach:1995kd, Ecker:2026akf,Ecker:2026joz,Ecker:2026zps}.
    \item Each successive higher central density branch examined beyond GRHA has one additional physical growing mode, supporting their interpretation as the higher-codimension fixed points associated with the relativistic Hunter hierarchy \cite{1977ApJ...218..834H,Koike:1999eg,Maeda:2001jh}. We will discuss these branches and their perturbation spectra in a follow-up paper.
    Accessing these multicritical solutions would require fine-tuning one independent initial data parameter per physical growing mode. It would be interesting to observe this critical behaviour in the full Einstein--Euler system. 
    \item The irrelevant modes display a regular arrangement in the complex plane that suggests an underlying analytic structure. Subdominant modes are difficult to extract from numerical time evolutions \cite{Koike:1999eg,Gundlach:1999cw}, and so this method therefore gives access to analytic structure that was previously too difficult to observe.
    \item With the critical spacetime and its perturbations under analytic control, it is also possible to investigate how quantum corrections modify the geometry and critical scaling \cite{BradyOttewill:1998,Zahn:2026SelfSimilar,Tomasevic:2025clf,Wu:2026twk}.
\end{itemize}

Gravitational collapse has many fascinating features, affecting structure formation at various scales in the universe \cite{Press:1973iz,Navarro:1995iw,Kehle:2024vyt,Angelopoulos:2026bez}. Although our focus here was on critical black hole formation, we believe that the results obtained here provide a starting point for exploring these questions analytically.

\section*{Acknowledgements}

We are grateful to Luis Álvarez-Gaumé, Yilber Fabian Bautista, Diego Blas, Bruno Bucciotti, Mihalis Dafermos, Daniele Dorigoni, Will East, Florian Ecker, Roberto Emparan, Laura Engelbrecht, Miguel Escudero, Dimitrios Giataganas, Irfan Glogić, Daniel Grumiller, Carsten Gundlach, Mahir Hadžić, Tomáš Hale, David Hilditch, Diego Hofman, Shota Komatsu, Shiraz Minwalla, Donal O'Connell, Gerben Oling, Alessandro Piazza, Frans Pretorius, Tomás Reis, Jorge Miguel da Rocha, Slava Rychkov, Agustín Sabio Vera, Jorge Santos, Rajat Sharma, Pau Solé-Vilaró, Marija Tomašević, Miguel A. Vázquez-Mozo, Daniel Waldram, Tom Westerdijk, and Toby Wiseman for many useful discussions. Some  computations presented here were performed using the INFN computing cluster in Pisa. Parts of this work were presented by CC at the ``Horizons, Singularities and Censorship in Gravitational Collapse'', held at the IST in Lisbon, and in seminars at Edinburgh, Imperial College, and Vienna; and by GLP at CERN, the Amsterdam string workshop, and at the QUEST 2026 conference in Pisa. We are grateful to the participants for questions and comments. CC and GLP are supported by the ERC (NOTIMEFORCOSMO, 101126304), by Scuola Normale, and by INFN (IS GSS-Pi). GLP is also supported by the Italian Ministry of Universities and Research (MUR) under contract 20223ANFHR (PRIN2022).

\bibliographystyle{apsrev4-1}
\bibliography{references}

\end{document}